\documentclass[aps,prl,superscriptaddress,twocolumn,10pt]{revtex4-2}
\usepackage{graphicx}
\usepackage{amsmath}
\usepackage{dcolumn}
\usepackage{bm}
\usepackage{xcolor}
\usepackage{hyperref}

\def\gtorder{\mathrel{\raise.3ex\hbox{$>$}\mkern-14mu
 \lower0.6ex\hbox{$\sim$}}}
\def\ltorder{\mathrel{\raise.3ex\hbox{$<$}\mkern-14mu
 \lower0.6ex\hbox{$\sim$}}}

\begin{document}


\title{Scaling models for the EMC effect and its isospin dependence}

\author{Abhyuday Sharda}
\affiliation{University of Tennessee, Knoxville, TN 37996, USA}

\author{John Arrington}
\email{Corresponding author: jarrington@lbl.gov}
\affiliation{Nuclear Science Division, Lawrence Berkeley National Laboratory, Berkeley, CA 94720, USA}

\author{Nadia Fomin}
\email{nfomin@utk.edu}
\affiliation{University of Tennessee, Knoxville, TN 37996, USA}

\author{David Gaskell}
\affiliation{Thomas Jefferson National Accelerator Facility, Newport News, VA 23606, USA}

\date{\today}

\begin{abstract}
While the EMC effect has historically been parameterized as a function of nuclear mass or average nuclear density, modern calculations and new measurements of the A dependence in light nuclei suggest a more complicated connection to nuclear structure. The observation that the EMC effect scales with the contribution of short-range correlations in nuclei suggests that there may also be a flavor dependence to the EMC effect, which has generally been neglected. In this paper, we take a variety of simple hypotheses for the origin of the EMC effect and evaluate their impact in light nuclei using \textit{ab initio} nuclear structure calculations. From this, we can predict both the A dependence of the EMC effect in light nuclei and the isospin dependence for each of these hypotheses. These provide an estimate of the range of potential flavor-dependent effects in nuclear pdfs, as well as predictions that can be tested using recent measurements of a range of light nuclei. We find that multiple models predict very similar results for the EMC effect in stable and even unstable light nuclei, making it difficult to separate these different physical pictures. However, while the overall EMC effect of these models is very similar, they make very different predictions for the flavor-asymmetry of the EMC effect, providing a way to distinguish between different underlying mechanisms, and the possibility of explaining the underlying cause of the correlation between the EMC effect and SRCs.

\end{abstract}

\maketitle


The original observation~\cite{aubert83} and subsequent confirmation~\cite{Bodek:1983qn} of the modification of inelastic structure functions in nuclei, the so-called EMC effect, resulted in a significant shift in the understanding of the role of quark and gluon degrees of freedom in the atomic nucleus. The idea that quark distributions in nucleons would be impacted by the nuclear environment was surprising given the modest scale of nuclear binding energies. Models of the EMC effect have included conventional nuclear effects (convolution, binding), effects from nuclear pions, dynamical rescaling, and six quark bags, among others. More recent explanations have described the effect in terms of quarks interacting with meson fields in the nucleus~\cite{Cloet:2006bq}. The EMC effect and an overview of theoretical explanations can be found in~\cite{Arrington:2021vuu, malace14, geesaman95}.

\begin{figure}[htb]
\center
\includegraphics[width=0.98\columnwidth, trim={5 0 45 45}, clip]{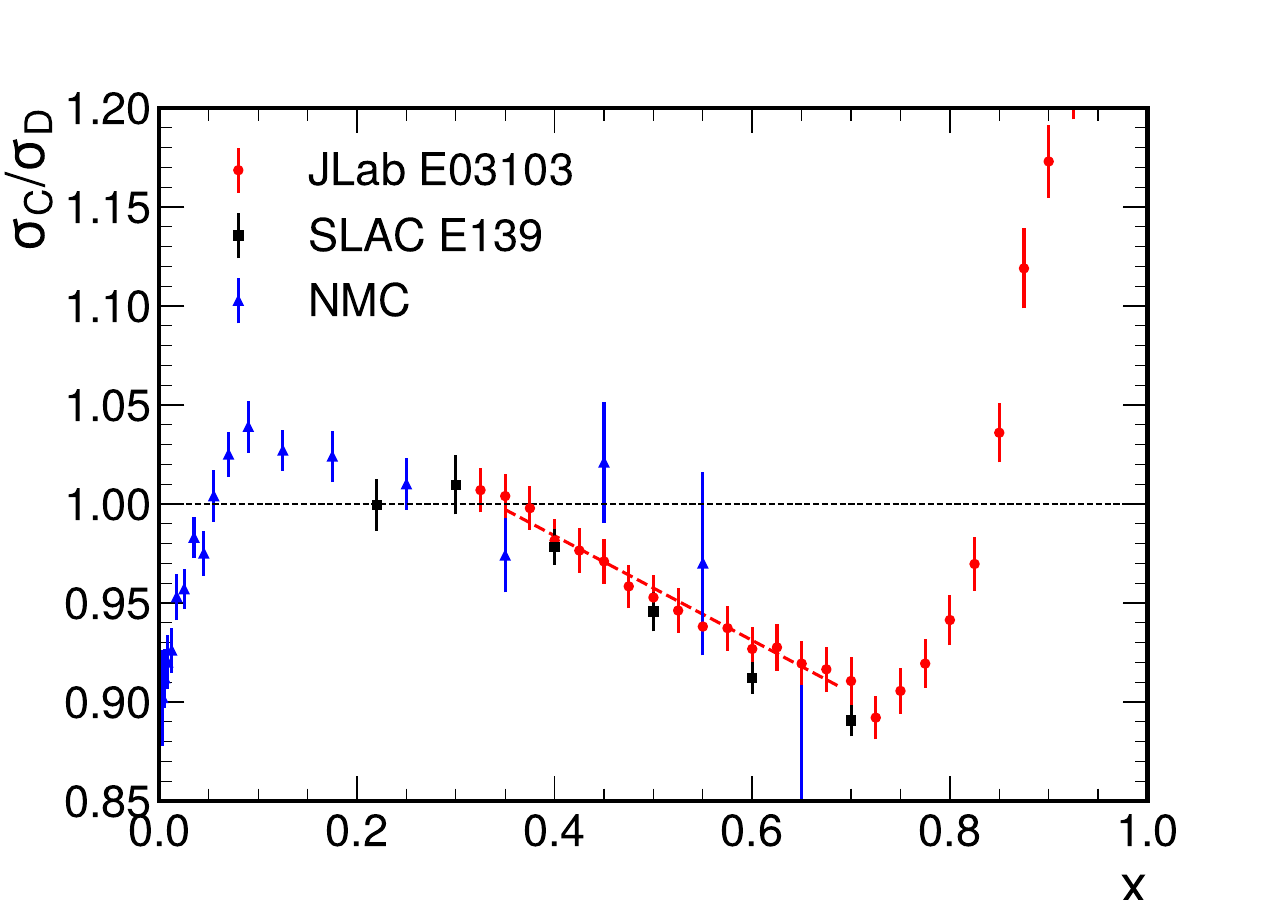}
\caption{EMC ratio $(\sigma_A/A)/(\sigma_D/2)$ for carbon from SLAC E139~\cite{slace139}, NMC~\cite{NewMuon:1995tgs, NewMuon:1995cua}, and Jefferson Lab (6 GeV)~\cite{Arrington:2021vuu}. A key development from the Jefferson Lab measurements was the insight that the slope of a linear fit to the cross section ratio from $x\approx0.3$ to 0.7 provides superior relative precision as compared to the size of the ratio at fixed $x$.  An example of such a fit is shown by the dashed red curve in the plot.}
\label{fig:emc_effect_example}
\end{figure}

An example of the carbon-to-deuterium cross section ratio per nucleon, $(\sigma_A/A)/(\sigma_D/2)$, plotted vs. $x$ is shown in Fig.~\ref{fig:emc_effect_example}.  The distribution is typically divided into four regions: $i)$ low $x$ ($<0.1$), where nuclear shadowing effects dominate, $ii)$ $0.1<x<0.3$ where the ratio shows a modest enhancement (anti-shadowing), $iii)$ $0.3<x<0.7$ where the cross section ratio is suppressed, and $iv)$ $x>0.7$, where the ratio shows an increase due to nuclear Fermi motion effects. Region $iii$ is known as the "EMC effect" region and contains the unexplained nuclear effects of interest.

Despite the significant interest generated by the early measurements, a systematic and precise measurement of the EMC effect at large $x$ was not made until ten years later by the SLAC E139 experiment~\cite{slace139}. Typically, attempts to describe the EMC effect assumed that the magnitude of the effect scaled with (average) nuclear density or as a simple function of $A$. Such descriptions made sense in the context of mean field models and were consistent with the nuclear dependence observed by E139.  

Later measurements at Jefferson Lab~\cite{seely09, Arrington:2021vuu} showed that this simple scaling broke down in light nuclei, with $^9$Be showing a large EMC effect despite having a very low average nuclear density. Ref.~\cite{arrington12c} compared the world EMC effect measurements to various models used at the time and found that the observed A dependence was not proportional to A$^{-1/3}$ or the average nuclear density, but instead scaled with the 'local' nuclear density. In that work, the 'local' nuclear density was assumed to scale with the probability of two nucleons being very close together, with two different specific definitions yielding nearly identical results. 

Shortly after the JLab EMC effect results became available, measurements probing the contribution of short-range correlations (SRCs) in nuclei showed a very similar nuclear dependence in light nuclei~\cite{fomin12}. SRCs are generated by the short-distance part of the N-N interaction and are sensitive to the inter-nucleon spacing. For most nuclei, increasing density means smaller inter-nucleon separation, and so the SRC contribution was expected to scale with nuclear density~\cite{Frankfurt:1988nt, frankfurt93, egiyan03, sargsian03}. However, a nucleus like $^9$Be, which has significant cluster structure~\cite{Arai:1996dq}, can have a low average density due to the separation between the clusters, but still have a large probability for two nucleons to be very close together. 

Earlier works had pointed out that both the size of the EMC effect and the contribution of SRCs showed the same behavior, scaling approximately with ln($\rho$)~\cite{Higinbotham:2010ye, weinstein11}. Once the anomalous behavior of $^9$Be was measured in the EMC effect~\cite{seely09} and SRC contributions~\cite{fomin12}, it became clear that the correlation between the two effects went beyond a simple scaling with density.

The original hypothesis for the large EMC effect in $^9$Be was that the nucleon modification contributing to the EMC effect was driven by nucleon overlap rather than simply the average nuclear density. In this picture, the large short-distance contribution due to the clustering in $^9$Be drives both the SRC contribution, due to the small NN separation, as well as the EMC effect, due to nucleon overlap. Another idea was that the EMC effect is driven by off-shell effects which are largest for the high-momentum (high-virtuality) nucleons~\cite{weinstein11}. In this model, it is the presence of high-momentum nucleons in SRCs that directly generates the EMC effect. This is closely related to the idea that separation energy is a large component of the EMC effect~\cite{Saito:2005rv, arrington12c}, as the contribution of high-momentum nucleons associated with SRCs has a significant impact on the separation energy. Ref.~\cite{arrington12c} examined the correlation between the EMC effect and the presence of SRCs using both of these pictures and found that the correlation was somewhat improved when assuming that the EMC effect is driven by the local density ("LD" model) than when assuming it is driven by high-virtuality nucleons ("HV" model). However, the difference is only at the level of 2 standard deviations, and there are model-dependent assumptions that go into this sort of analysis, leaving the question of local density vs high virtuality open.  A similar comparison~\cite{arrington19}, based on a modified HV model~\cite{Schmookler19}, yielded a similar conclusions, although because the explicit flavor dependence in this HV model has minimal impact, this is essentially equivalent to the analysis of Ref.~\cite{arrington12c}.

In this paper, we expand on the analysis of Ref.~\cite{Arrington:2015wja} and examine a set of models that make simple assumptions about what drives the EMC effect, using \textit{ab initio} calculations of nuclear structure for A$\le$12 nuclei~\cite{Wiringa2014} to make predictions of the A dependence of the EMC effect in each case. This allows us to predict the A dependence for light nuclei, including nuclei for which it has not yet been measured. In addition, we can use these results to look at the isospin dependence of the EMC effect. An early calculation~\cite{Cloet:2009qs} was developed to examine the potential impact of the EMC effect on the NuTeV anomaly. The topic has become of increased interest after extractions of $F_{2n}/F_{2p}$ from $^3$H and $^3$He~\cite{JeffersonLabHallATritium:2021usd}, with global fits including these data~\cite{Cocuzza:2021rfn, AKP23, Cocuzza:2026vey} suggesting a significant flavor dependence of the EMC effect, although other explanations are possible~\cite{Hague:2023tqs, Li:2023yda}.


We examine four simple scaling models for the EMC effect to make predictions for the overall EMC effect and its flavor dependence. In each case, we assume that the EMC effect scales with a specific nuclear property and use the \textit{ab initio} calculations of Ref.~\cite{Wiringa2014} to evaluate these quantities. We use four different assumptions about how the EMC effect scales. Details of the calculations are provided in the supplemental material~\cite{supplemental} and some tests of the systematic uncertainties in these extractions are presented in a later section:

\begin{itemize}

    \item Nuclear density (ND): The EMC effect scales with the average density of the nucleus, calculated from the one-body $\rho(r)$ distributions with the struck nucleon excluded. To avoid having the struck nucleon contribute to its own EMC effect, we apply a reduction factor of (A-1)/A to the density when estimating the size of the EMC effect. 

    \item Local density (LD): The EMC effect scales with the local density. This is estimated by determining the expected number of other nucleons within 1~fm of the struck nucleon, evaluated using the two-body $\rho(r_1,r_2)$ densities.
    
    \item High virtuality (HV): The EMC effect is proportional to the fraction of nucleons at large momenta (above 2~fm$^{-1}$), calculated from the 1-body nucleon momentum distribution $n(k)$
    
    \item Kinetic energy (KE): The EMC effect scales with the average kinetic energy of the nucleon, calculated from the 1-body nucleon momentum distribution $n(k)$, but with a cutoff at $k=5$~fm$^{-1}$ to avoid the noisy region of the calculations.

\end{itemize}

Note that the last two models (HV and KE) are quantitatively very similar. The fraction of nucleons at large momentum is closely related to the relative contribution of 2N-SRCs to the nucleus, and these also provide a large part of the kinetic energy. These are also closely connected to the separation energy of the nucleus~\cite{arrington12c, Arrington:2022sov}. These will also be closely connected to the predictions examining scaling in terms of the Coulomb-corrected nuclear binding energy~\cite{Wang:2014rxa}.

For isoscalar nuclei, we calculate the scaling quantity $S_A$ for a given model, e.g. $\langle \rho'_A \rangle$ for the ND model, as a function of A and assume that the nuclear modification scales with this quantity. Because the experimental measurement of the EMC slope uses A/D ratios, the slope of the experimental EMC effect for the deuteron is zero, and we take $S_A-S_D$ as the quantity that should be proportional to the EMC effect. Because this approach only provides the relative EMC effect for different nuclei, we present the results in terms of the normalized EMC slope, $(S_A-S_D)/(S_{^{12}C}-S_D)$, which yields zero for the deuteron and unity for carbon. 

Note that the description above summarizes the models for isoscalar nuclei, where the proton and neutron distributions are essentially identical. In the detailed calculations~\cite{supplemental}, we present these quantities separately for protons and neutrons and use this to apply the EMC effect to the proton and neutron contributions. We then combine the proton and neutron contributions, weighted by the number of protons and neutrons and by the e-p and e-n cross sections, to obtain the conventional EMC effect and then fit the slope. For identical proton and neutron distributions in an isoscalar nucleus, this reduces to the version described above, apart from the small proton-neutron mass difference retained in the KE calculation. 

\begin{figure}[htb]
\center
\includegraphics[width=0.98\columnwidth, trim={5 10 5 5}, clip]{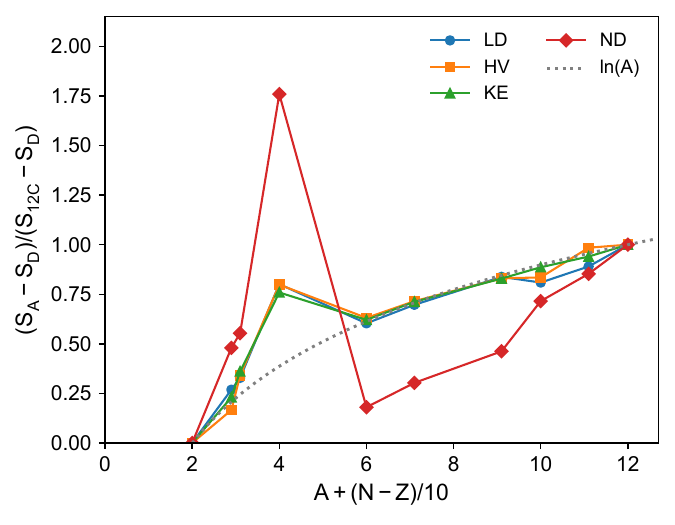}
\caption{The normalized EMC slopes, $(S_A-S_D)/(S_{^{12}\mathrm{C}}-S_D)$, for the stable light nuclei in the four scaling models described above, plotted against $A+(N-Z)/10$ to make it possible to distinguish $^3$H and $^3$He. The dotted grey curve denotes $\ln(A)$ scaling, with no isospin dependence.}
\label{fig:emc_scaling_ashifted}
\end{figure}

Figure~\ref{fig:emc_scaling_ashifted} shows the normalized EMC slope vs A for all of the stable and long-lived nuclei up to $A=12$. The $\ln(A)$ reference curve uses the same deuteron subtraction and carbon normalization, $[\ln(A)-\ln(2)]/[\ln(12)-\ln(2)]$, evaluated continuously in $A$ rather than at the isotope-offset positions. It is a reference scaling curve, not a fit to the calculated points. The ND ("average density") model is significantly different from the other models, predicting a much larger EMC effect for $^4$He and a significantly smaller EMC effect for $6 \le A \le 9$. This prediction that the EMC effect is much larger for $^4$He than for carbon and much smaller for $^9$Be than for carbon, inconsistent with the data on light nuclei from JLab~\cite{seely09, Arrington:2021vuu, HallC:2022utd}. The other models yield qualitatively similar predictions for the light nuclei.

\begin{figure}[htb]
\center
\includegraphics[width=0.98\columnwidth, trim={5 10 5 5}, clip]{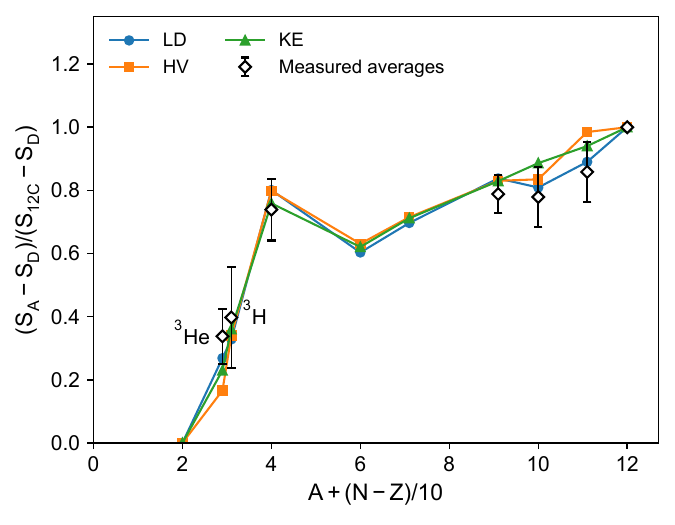}
\caption{The normalized EMC slopes, $(S_A-S_D)/(S_{^{12}\mathrm{C}}-S_D)$, for the LD, HV, and KE models as well as for the data (hollow diamonds) plotted against $A+(N-Z)/10$ to make it possible to distinguish $^3$H and $^3$He. Note that there is a 6.3\% scale uncertainty on the $A<12$ nuclei, due to the uncertainty in the carbon EMC slope used to extract the normalized slopes.}
\label{fig:emc_scaling_data}
\end{figure}

Figure~\ref{fig:emc_scaling_data} compares the normalized EMC slopes to world data, with the ND model removed to allow for a more precise comparison. Black diamonds show the normalized EMC slope taking an average of measurements from the same nuclei using data from Refs.~\cite{slace139, seely09, Arrington:2021vuu, HallC:2022utd, JeffersonLabHallATritium:2024las}. For the SLAC E139~\cite{slace139} and JLab E03-103~\cite{seely09} extractions, we take the slopes from Ref.~\cite{Arrington:2021vuu}, which is the final analysis of E03-103 and includes consistent isoscalar corrections to the SLAC data. The experiment-average EMC slope for $^{12}$C is $0.2517\pm0.0159$, and we use this value in calculating the normalized EMC slope but do not include its 6.3\% uncertainty in the normalized slope for the other nuclei; this is a common 6.3\% scale uncertainty that is not shown in the error bars for the individual nuclei. Note that the published MARATHON $^3$He slope uses a different isoscalar correction from the other $^3$He measurements. We exclude the data of Ref.~\cite{Schmookler19} as it only includes $^{12}$C and because the use of an older radiative correction formalism yields a significant change compared to other measurements, as shown in~\cite{Moran:2024aou}.

As a diagnostic comparison for the six measured targets other than carbon, we minimize $\chi^2=\sum_i[(y_i-\alpha M_i)/\sigma_i]^2+[(\alpha-1)/0.0631]^2$, where $y_i$ and $\sigma_i$ are the normalized measured slopes and their target uncertainties, and $\alpha$ represents the common carbon-normalization scale. The resulting values are 1.58 (LD), 5.82 (HV), 3.14 (KE), and 113.07 (ND). The best-fit scales for LD, HV, and KE lie between 0.959 and 0.972. This comparison treats the remaining target uncertainties as independent and does not resolve the differing $^3$He isoscalar corrections or other inter-experiment correlations; it is not a precision model-selection test.

The data are in good agreement with all three of these models, and the uncertainties of the data do not provide significant ability to differentiate between the models. While the heavier nuclei are in better agreement with the LD model, the common uncertainty due to the normalization of the carbon slope allows all of these points to shift up together, yielding good agreement with the other models. Data from JLab experiment E12-10-008~\cite{e1210008} are under analysis and will provide EMC slopes for all of the nuclei shown here except for $^3$H, including $^{6,7}$Li. The addition of these nuclei combined with the expected improved precision for $^{10,11}$B, will increase the sensitivity of the comparison of the data to different predictions. These new data will have limited ability to differentiate between the models (after excluding ND), but being unusually low-density nuclei, the Li isotopes may yield important information if they do not agree with these predictions. 

While these models give very similar predictions for the A dependence of the EMC effect, they predict significantly different isospin-dependent effects. Before examining the isospin dependence, we examine some sources of uncertainties associated with evaluating these models. For the LD model, a cutoff is applied to determine the fraction of the time that nucleons are 'close' to other nucleons. Using distance cutoffs of 0.8, 1.0, and 1.2~fm gives an RMS scatter about their mean of order 0.005 in the normalized slope for the stable/long-lived nuclei, with a maximum of 0.0123 for $^4$He. For the HV model, the nominal calculation uses the fraction of nucleons above 2~fm$^{-1}$, where SRCs are expected to dominate~\cite{Arrington:2022sov, Fomin:2026swt}. We vary this cutoff between 1.0 and 2.0~fm$^{-1}$ and summarize the sensitivity using the RMS scatter about the mean of the three normalized predictions at 1.5, 1.75, and 2.0~fm$^{-1}$. For the stable/long-lived set this scatter is at most 0.0109; cutoffs below 1.5~fm$^{-1}$ probe more of the mean-field contribution. For the KE model, we compare calculation of the kinetic energy over the full momentum range and with a cutoff at 5~fm$^{-1}$, to ensure that the noise in the \textit{ab initio} calculations at very large momenta do not impact the result. For the stable/long-lived set, the maximum absolute change in the normalized KE slope is 0.0111. The unweighted mean ratio of full-range to truncated normalized predictions for $3<A<11$ is 0.9893 when all available nuclei in that mass interval are included. These cutoff checks indicate variations of order 0.01 for the stable/long-lived predictions; they are not a complete model uncertainty and should not be interpreted as a universal upper bound for short-lived nuclei. 

\begin{figure}[htb]
\center
\includegraphics[width=0.95\columnwidth, trim={5 10 5 5}, clip]{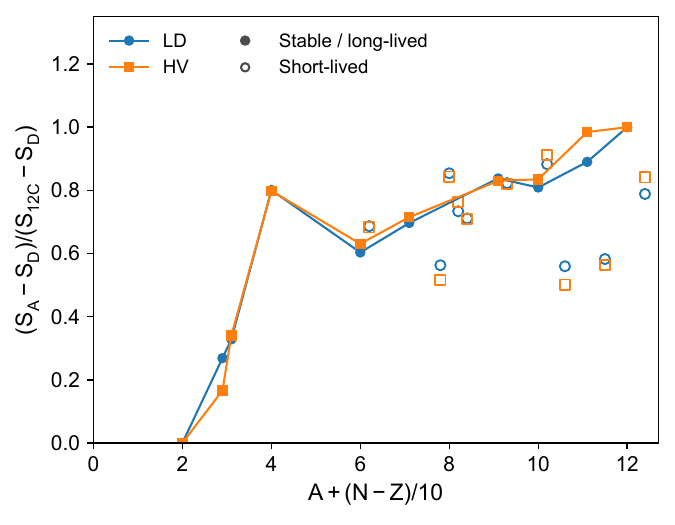}
\caption{The normalized EMC slopes, $(S_A-S_D)/(S_{^{12}\mathrm{C}}-S_D)$, for the stable (solid) and unstable (hollow) nuclei plotted against $A+(N-Z)/10$ to make it possible to distinguish nuclei with the same value of A.}
\label{fig:emc_scaling_unstable}
\end{figure}

For these models, we can also calculate the expected EMC effect for short-lived nuclei. Figure~\ref{fig:emc_scaling_unstable} shows the predictions for both stable (solid points) and unstable (hollow points) nuclei. For clarity, we show the LD and HV models, using $r_{\max}=1$~fm and $k_{\min}=2$~fm$^{-1}$. The corrected calculations do not show a systematically larger SD--HV separation for short-lived nuclei: the largest absolute difference in their normalized slopes is about 0.056, compared with about 0.096 for $^{11}$B. The KE and HV predictions differ by at most 5.6\% for the short-lived nuclei other than $^8$B; for $^8$B, KE gives 0.647 and HV gives 0.512, a 26.4\% difference relative to HV. Thus, the two momentum-based prescriptions are similar for most, but not all, of these nuclei.

\begin{figure}[htb]
    \begin{center}
    \includegraphics[width=0.98\columnwidth, trim={5 10 5 5}]{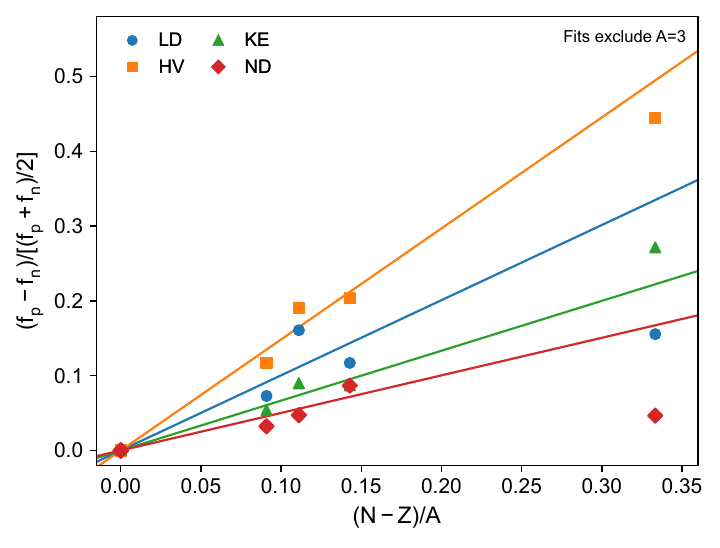}
    \caption{Fractional proton-neutron modification asymmetry, $I_A=(f_p-f_n)/[(f_p+f_n)/2]$, versus $(N-Z)/A$ for stable/long-lived nuclei. $^3$He is omitted to enlarge the displayed region; $^3$H is shown, but both $A=3$ nuclei are excluded from the fits. Solid lines are unweighted fits through the origin to the remaining stable/long-lived nuclei; only $^7$Li, $^9$Be, and $^{11}$B have non-zero neutron excess and determine the slopes.}
    \label{fig:emc_isospin}
    \end{center}
\end{figure}

In the previous section, we provided predictions for the EMC effect in light nuclei based on our four scaling models. Because we determine the size of the EMC effect for protons and neutrons separately, as they have different distributions in non-isoscalar nuclei, we can also compare the EMC effect for protons and neutrons to extract the isospin dependence of the EMC effect. We use the same procedure described above to determine the modification to the proton and neutron structure functions and plot the fractional difference between proton and neutron versus the relative neutron excess.  The results for stable and long-lived nuclei are shown in Figure~\ref{fig:emc_isospin}. The $^3$H result is shown but is excluded from the unweighted linear fits (solid lines), as its predicted behavior differs from that of the other nuclei and would dominate the fit due to its large neutron excess. This is similar to the different behavior of $^3$H in the isospin dependence of 2N-SRCs observed in Ref.~\cite{Li:2022fhh}.

\begin{figure}[htb]
    \begin{center}
    \includegraphics[width=0.98\columnwidth, trim={5 10 5 5}]{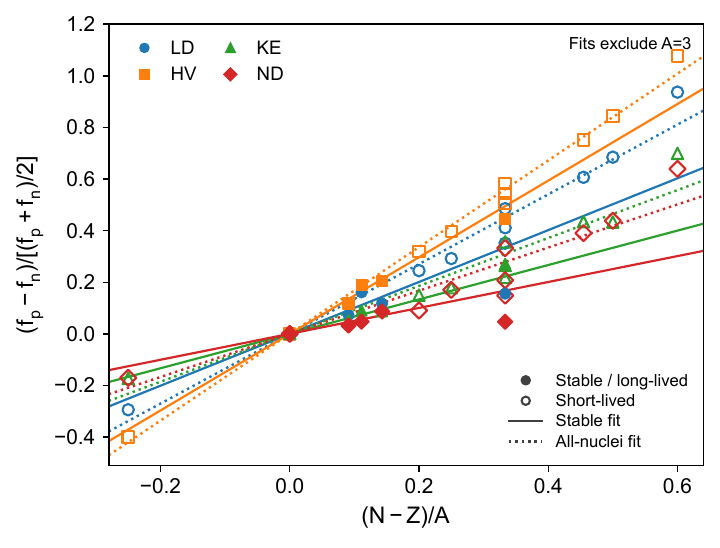}
    \caption{Same as Fig.~\ref{fig:emc_isospin}, but including both stable/long-lived nuclei (filled markers) and short-lived nuclei (open markers), including proton-rich $^8$B. $^3$He is omitted, while $^3$H is displayed but excluded from the fits. Solid lines show the stable/long-lived fits and dotted lines the all-nuclei fits}
    \label{fig:emc_isospin_all}
    \end{center}
\end{figure}

Figure~\ref{fig:emc_isospin_all} shows the isospin dependence of the EMC effect vs. fractional neutron excess, including the short-lived isotopes and the proton-rich nucleus $^8$B. $^3$He is omitted; its asymmetry is approximately opposite to that of $^3$H. Solid lines repeat the stable/long-lived fits, while dotted lines show fits to all nuclei; both exclude $A=3$. The short-lived nuclei follow the same qualitative trend as the stable nuclei but increase the slope of the isospin dependence vs neutron excess. 

All of these scaling models, as well as the calculation of Ref.~\cite{Cloet:2009qs}, show the same qualitative effect: an increase in the EMC effect for protons relative to neutrons in neutron-rich nuclei. This is natural for all of these models. For the HV and KE models, the dominance of np-SRC configurations means that the number of protons and neutrons at high momentum will be identical in isoscalar nuclei~\cite{Arrington:2022sov, Fomin:2026swt}, meaning that the fraction of protons in SRCs is larger in neutron-rich nuclei. Neutron-rich nuclei generally have a neutron skin, leading to the excess neutrons being in a lower density region, reducing the average density that they experience and the average number of nearby nucleons. However, the different models give significantly different predictions for the magnitude of the isospin dependence. Based on the slope of the fits, the isospin dependence varies by a factor of 2-3 between the minimal and maximal predictions, somewhat less if the ND result is excluded. 

In addition to measuring the EMC effect in light nuclei, the recently completed JLab experiment E12-10-008~\cite{e1210008} measured the EMC effect in medium-to-heavy nuclei, covering a significant range in N/Z. This will provide some sensitivity to the isospin dependence, although it will be a first attempt to separate the A dependence from the isospin dependence and it is not clear how well these can be isolated as there is a strong correlation between the nuclear mass and the N/Z ratio. In addition, the isospin dependence of the EMC effect is less sensitive to isospin-dependent effects on the neutron rich side, where all measurements on heavy nuclei were made. The proton EMC effect goes up and the neutron goes down for neutron-rich nuclei, and while the larger e-p cross section emphasizes the increase of the proton modification, the increased number of neutrons increases the contribution of the smaller modification of the neutron. The effect is much larger for proton-rich nuclei, as shown in Ref.~\cite{Cloet:2009qs}, but these are very challenging to measure.

While the impact of the isospin dependence is small for the conventional EMC effect in neutron-rich nuclei, there are more direct ways to extract the isospin dependence of the EMC effect. The inclusion of the MARATHON~\cite{JeffersonLabHallATritium:2021usd} measurements of nuclear pdfs from $^3$H and $^3$He in global pdf analysis suggests the need for flavor-dependent nuclear effects~\cite{Cocuzza:2021rfn, AKP23, Cocuzza:2026vey}. However, these extractions are very sensitive to the assumptions made, including the assumed isospin structure of higher-twist effects~\cite{AKP23, Cerutti:2025yji}. The small size of the nuclear modification in the A=3 nuclei, combined with the current model dependence of these analyses, makes it challenging to cleanly and precisely extract the isospin dependence. A future $^3$H-$^3$He experiment~\cite{e1226011} aims to improve the situation by providing constraints on some of the flavor-dependent effects, while work continues to improve QCD global fits and better understand their sensitivity to the assumptions of the analysis. A more promising approach is measurements of the EMC effect using parity-violating electron scattering. The PVEMC experiment~\cite{e1222002, SoLID-WP:2022iod, Beminiwattha:2023est} proposed making precision measurements of parity-violating electron scattering from the neutron-rich nucleus $^{48}$Ca. The parity-violating asymmetry is independent of the overall size of the EMC effect, yielding sensitivity directly to the difference between nuclear modifications for up and down quarks.


We use \textit{ab initio} calculations of nuclear structure in light nuclei to make predictions for the EMC effect under a variety of different assumptions about the underlying driving force for nuclear pdf modification. Previous works have examined the EMC-SRC correlation under different assumptions about the nature of the correlation to try to identify which picture yields the best correlation~\cite{arrington12c} or the most universal EMC effect per deuteron~\cite{arrington19}. These tests show only a 2-sigma preference for the density-driven model over the high-momentum explanation, further weakened by the fact that they involve additional assumptions, e.g. about the potential isospin-dependence in the density-driven explanations. 

Our examination of the four selected scaling models again demonstrates that average nuclear density and $\ln(A)$ scaling do not describe existing data, mainly due to the behavior of $^4$He and $^9$Be~\cite{seely09, arrington12c}. It also demonstrates that these models do a systematically worse job of describing $^3$H, $^3$He, and $^{10,11}$B. The other models make very similar predictions, with LD giving the smallest diagnostic $\chi^2$ but with the present uncertainties, it does not establish a significant preference among LD, HV, and KE. The inclusion of unstable light nuclei does not significantly improve the ability to differentiate between these models, but does show that the EMC effect can vary dramatically (and non-monotonically), even examining a limited region of A (e.g. from A=8-13), again highlighting the importance of accounting for the detailed nuclear structure. Data is currently under analysis that will provide the EMC slopes for all stable nuclei up to A=12, which will provide additional insight~\cite{e1210008} in the behavior of the EMC effect in light nuclei. But even with the addition of new light targets and improved extractions of the EMC slope, it appears unlikely to be sufficient to provide a definitive answer.  

While the conventional EMC effect is limited in its ability to differentiate between these models, we can also predict the isospin dependence of the EMC effect for these scaling models. They all have similar qualitative behavior -- an increased EMC effect for protons in neutron-rich nuclei -- but the size of the isospin dependence varies by a factor of 3 for the stable/long-lived fits (2 for the all-nuclei fits), with $A=3$ nuclei excluded in all cases as they are significant outliers for all models, and $^3$He has already shown differences from heavy nuclei in the isospin structure of its 2N-SRCs~\cite{Li:2022fhh}. This suggests that measurements of the isospin dependence of the EMC effect will have much greater sensitivity to the underlying source of the EMC effect. Parity-violating electron scattering, in particular, allows for a clean isolation of the isospin dependence and has the sensitivity to significantly constrain the isospin dependence~\cite{e1222002, SoLID-WP:2022iod, Beminiwattha:2023est}. The study of the nuclear pdfs at $x>1$, often described as the distribution of super-fast quarks, also provides some differentiation between models of the EMC effect that assume the modification is associated with nucleon overlap as opposed to high nucleon virtuality~\cite{sargsian03, fomin10, Freese:2015ebu, Arrington:2022sov, Accardi:2023chb, Kim:2023tnc}


This work was supported in part by the Department of Energy's Office of Science, Office of Nuclear Physics, under contracts DE-AC02-05CH11231, DE-AC05-06OR23177, DE-SC0013615, and 89243126CSC000213.

\section{Supplemental Material: Detailed formalism and scaling functions}

We evaluate the four scaling hypotheses from the tabulated one-body densities, two-body densities, and momentum distributions of Ref.~\cite{Wiringa2014}. The nominal cutoffs are $r_{\max}=1$~fm (LD), $k_{\min}=2$~fm$^{-1}$ (HV), and $k_{\max}=5$~fm$^{-1}$ in the KE numerator. All integrals use piecewise-linear interpolation of the distributions, with cutoff endpoints included by interpolation. The formal infinite integration limits below denote the available tabulated ranges. The momentum distributions extend to $k=10$~fm$^{-1}$ for all nuclei with $A\geq3$ and to $k=20$~fm$^{-1}$ for the deuteron. 

The nominal scaling-function plots below use the ten stable/long-lived nuclei. Filled orange circles and open blue triangles denote protons and neutrons, respectively; marker fill identifies species, not nuclear stability. The displacement $(N-Z)/10$ separates isotopes of equal mass. No deuteron subtraction or carbon normalization is applied to these species plots.  From each quantity calculated as a potential driver of the EMC effect, we calculate a dimensionless small parameter for both the protons and neutrons, $f_{p,n}$, which will be used to predict the isospin-dependent EMC effect as well as the EMC effect for the full nucleus. We apply the linear modifications $1-f_px$ and $1-f_nx$ separately to the free proton and neutron structure functions, combine them with the appropriate $Z$ and $N$ weights, and divide by the corresponding unmodified sum. We then fit this ratio over the EMC region; thus the $x$ dependence of the neutron-to-proton structure-function ratio is retained rather than treated as an additive slope. The extraction and normalization are specified at the end of this section.

\subsection{Nuclear Density}

\begin{figure}[htbp]
\center
\includegraphics[width=0.94\columnwidth]{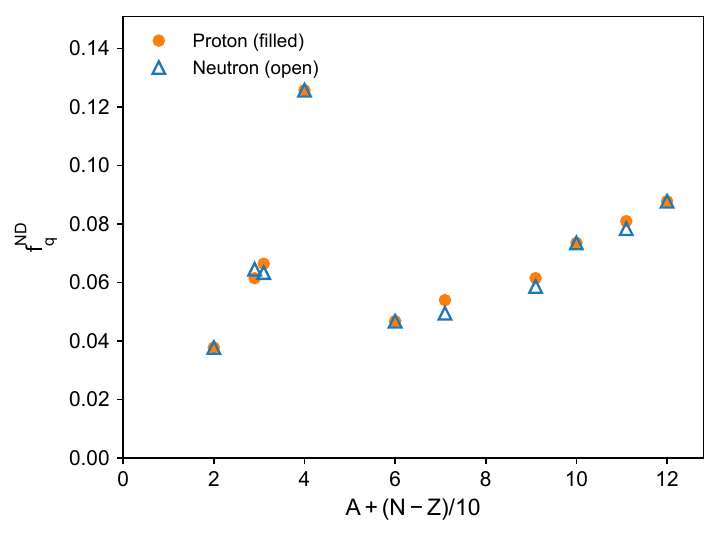}
\caption{EMC effect scaling factors in the ND model for protons (filled circles) and neutrons (open triangles) from Eq.~\ref{eq:density}.}
\label{fig:nd}
\end{figure}

Our first model assumes that the EMC effect scales with the average nuclear density. We begin by using the one-body densities to calculate the density seen by the struck nucleon coming from the protons in the nucleus:
\begin{equation}
 \langle\rho_p\rangle_q=\frac{\int \rho_p(r)\rho_q(r)r^2\,dr}{\int \rho_q(r)r^2\,dr},\qquad q=p,n,
\end{equation}
and do the same for the density coming from neutrons. The total average density seen by the nucleon is then
\begin{equation}
 \langle\rho\rangle_A^q=\frac{\int[\rho_p(r)+\rho_n(r)]\rho_q(r)r^2\,dr}{\int\rho_q(r)r^2\,dr},\qquad q=p,n.
 \label{eq:seenbyp}
\end{equation}
The neutron-sampled quantities are defined by interchanging $p$ and $n$. To exclude the struck nucleon's own contribution, the final ND calculation uses
\begin{align}
 \langle\rho'\rangle_p&=\frac{\int[(Z-1)\rho_p(r)/Z+\rho_n(r)]\rho_p(r)r^2\,dr}{\int\rho_p(r)r^2\,dr},\\
 \langle\rho'\rangle_n&=\frac{\int[(N-1)\rho_n(r)/N+\rho_p(r)]\rho_n(r)r^2\,dr}{\int\rho_n(r)r^2\,dr}.
\label{eq:density}
\end{align}
These factors are applied consistently to every nucleus, including deuterium and carbon. For identical proton and neutron density shapes in an isoscalar nucleus this reduces to $(A-1)/A$ times the full sampled density. Figure~\ref{fig:nd} shows the corresponding dimensionless ND factors for protons and neutrons in the stable/long-lived nuclei. This calculation treats the nucleons as point objects, and we have not included a correction for the finite nucleon size. However, this is a modest correction except for the very compact $^4$He nucleus, and the average density model is excluded by existing EMC effect data, with or without this correction. For the ND model, the small dimensionless parameter used to calculate the EMC effect is $f_{p,n}^{\rm ND} =  \langle\rho'\rangle_{p,n} / (1~{\rm fm}^{-3})$.

\subsection{Local Density}

\begin{figure}[htbp]
\center
\includegraphics[width=0.94\columnwidth]{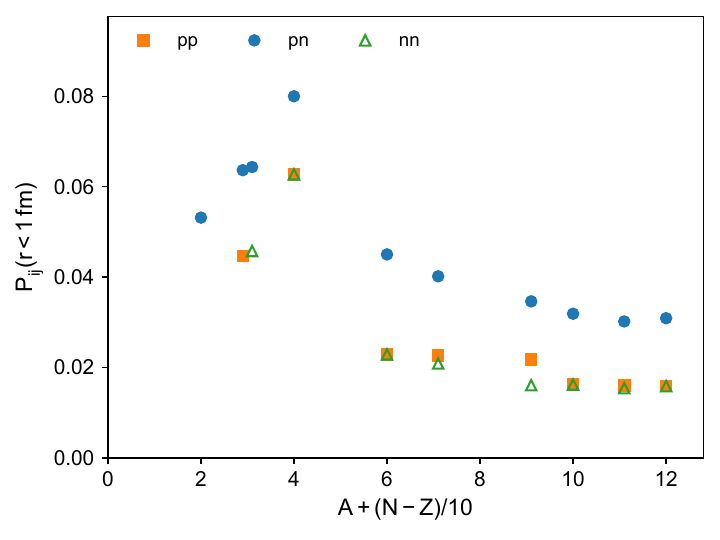} \caption{The $pp$, $pn$, and $nn$ pair probabilities for separations below 1~fm in the stable/long-lived nuclei from Eq.~\ref{eq:pairprob}. These are per-pair spatial probabilities, before weighting by partner multiplicities.}
\label{fig:pairs_close}
\end{figure}

\begin{figure}[htbp]
\center
\includegraphics[width=0.94\columnwidth]{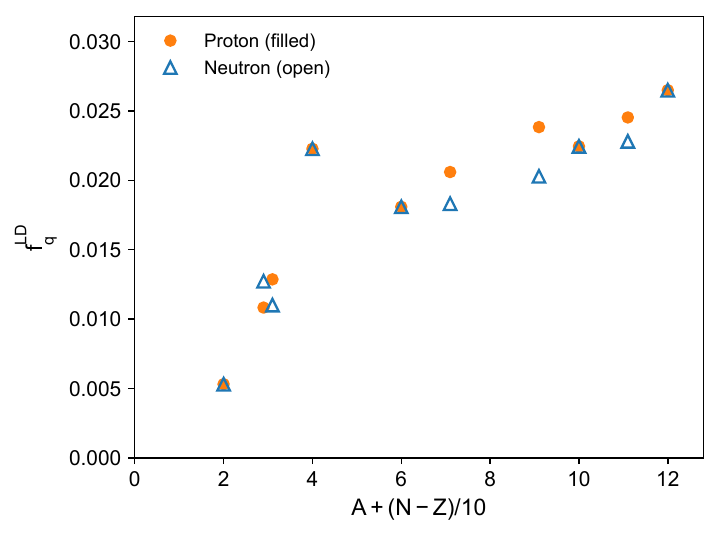}
\caption{EMC scaling factors in the LD model for protons (filled circles) and neutrons (open triangles), formed from the $pp$, $pn$, and $nn$ probabilities at $r_{\max}=1$~fm according to Eq.~\ref{eq:overlap}}
\label{fig:LD}
\end{figure}

The measurement that observed an anomalously high EMC effect in $^9$Be~\cite{seely09} attributed this to the high local density as seen by the nucleons. One way to parameterize this is to determine the expected number of other nucleons within a short distance of the struck nucleon which can be calculated using the two-body density functions. For each pair type $ij=pn,pp,nn$, define the probability that a randomly selected pair is separated by less than $r_{\max}$:
\begin{equation}
 P_{ij}=\frac{\int_0^{r_{\max}}\rho_{ij}(r)r^2\,dr}{\int_0^\infty\rho_{ij}(r)r^2\,dr}.
 \label{eq:pairprob}
\end{equation}
The nominal value is $r_{\max}=1$~fm, with 0.8 and 1.2~fm used to test the sensitivity of the prediction to this cutoff. Figure~\ref{fig:pairs_close} shows the individual pair probabilities for all isospin combinations. Weighting by the number of possible partners gives
\begin{align}
 f_p^{\rm LD}&=[N P_{pn}+(Z-1)P_{pp}]/10,\\
 f_n^{\rm LD}&=[Z P_{pn}+(N-1)P_{nn}]/10.
\label{eq:overlap}
\end{align}
The numerators are expected numbers of close partners, not probabilities for at least one neighbor. The common factor of 10 is chosen to yield a small value for the scaling parameter, roughly consistent with the other models. Figure~\ref{fig:LD} shows the local density scaling parameter for protons and neutrons in the stable nuclei.

\subsection{High Virtuality}

\begin{figure}[htbp]
\center
\includegraphics[width=0.94\columnwidth]{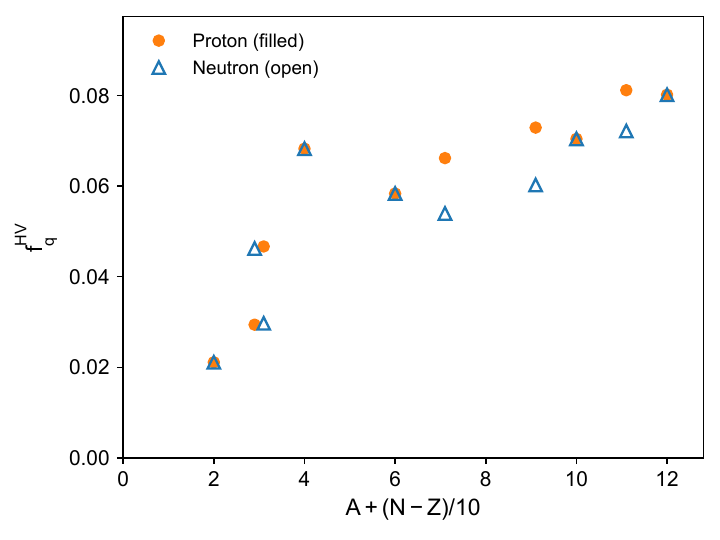}
\caption{EMC effect scaling factors for the HV model, from Eq.~\ref{eq:fracmom}.}
\label{fig:HV}
\end{figure}

For species $q=p,n$, the HV scaling factor the fraction of the time that a nucleon of type $q$ is above the momentum cutoff $k_{\min}$:
\begin{equation}
 f_q^{\rm HV}=\frac{\int_{k_{\min}}^\infty n_q(k)k^2\,dk}{\int_0^\infty n_q(k)k^2\,dk}.
 \label{eq:fracmom}
\end{equation}
We use $k_{\min}=2$~fm$^{-1}$ for the main results and compare this to $k_{\min}=1.0$, 1.25, 1.5, 1.75, and 2.0~fm$^{-1}$ to determine the sensitivity to the cutoff parameter. Figure~\ref{fig:HV} shows the HV scaling factors for protons and neutrons.

\subsection{Kinetic Energy}

\begin{figure}[htbp]
\center
\includegraphics[width=0.94\columnwidth]{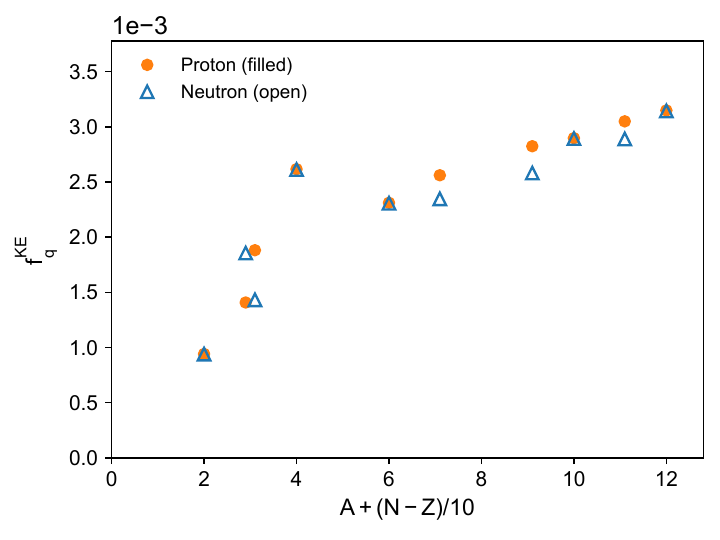}
\caption{EMC scaling factors $f_q^{\rm KE}=\langle K_q\rangle/(10^3~{\rm MeV})$ for protons (filled circles) and neutrons (open triangles).}
\label{fig:ke}
\end{figure}

The last model, closely connected to the HV model, assumes that the EMC effect scales with the mean kinetic energy of the nucleons. The mean non-relativistic kinetic energy is:
\begin{equation}
 \langle K_q\rangle=\frac{(\hbar c)^2}{2m_q}
 \frac{\int_0^{k_{\max}}n_q(k)k^4\,dk}{\int_0^\infty n_q(k)k^2\,dk},
 \label{eq:ke}
\end{equation}
We use the physical proton and neutron masses and set $f_q^{\rm KE}=\langle K_q\rangle/(10^3~{\rm MeV})$. The common normalization is chosen to give small dimensionless factors of comparable size to those in the other models; it does not fix an absolute EMC amplitude. The nominal numerator ends at $k_{\max}=5$~fm$^{-1}$; the denominator always uses the full tabulated distribution. This is a per-nucleon mean, not a species-total kinetic energy. Figure~\ref{fig:ke} shows the dimensionless KE scaling factors for protons and neutrons. 

To test the impact of choosing the non-relativistic kinetic energy, we replace it by:
\begin{equation}
 K_q^{\rm rel}(k)=\sqrt{m_q^2+(\hbar c k)^2}-m_q
\end{equation}
in the $n_q(k)k^2$-weighted numerator, retaining the same 5~fm$^{-1}$ cutoff, full-range denominator, and slope-extraction procedure. The largest absolute change in the deuteron-subtracted, carbon-normalized KE prediction is 0.004 for the stable/long-lived set ($^{10}$B), and 0.008 over all 20 nuclei ($^8$B). For this diagnostic only, with $A=3$ retained, the stable-neutron-rich isospin-fit coefficient changes from 0.775 to 0.755, and the all-nuclei coefficient changes from 0.913 to 0.883; these are not the $A=3$-excluded fits used in the main results.

\subsection{Extraction of the EMC effect}

Each model supplies small, dimensionless proton and neutron modification parameters $f_p$ and $f_n$, and the pdf modification for protons and neutrons are assumed to scale with these parameters. To estimate the EMC effect, we form the nuclear-to-free-nucleon ratio
\begin{align}
 R_{Z,N}(x)&=\frac{Z F_{2p}(x)[1-f_px]+N F_{2n}(x)[1-f_nx]}{Z F_{2p}(x)+N F_{2n}(x)}\nonumber\\
 &=1 - \Big[ \frac{Zf_p+N R_{n/p}(x)f_n}{Z+N R_{n/p}(x)} \Big]x .
 \label{eq:REMC}
\end{align}
This quantity is a ratio of the bound-to-free nucleons, and thus not yet the conventional nuclear-to-deuteron EMC ratio. We use Eq.~(31) and the parameters from Table~1 of Ref.~\cite{arrington09} to evaluate $R_{n/p}$, and thus $R_{N,Z}$, at $Q^2=10$~GeV$^2$. We then fit $R_{Z,N}$ to a straight line with a free intercept and define $S_A$ as the absolute value of its fitted slope, as with the EMC slope.
This gives the value of $S_A$ for each model, as described in the main paper, which is converted into the normalized EMC slope: 
\begin{equation} \mbox{Normalized EMC slope} = \frac{S_A-S_D}{S_{{}^{12}{\rm C}}-S_D}. \label{eq:normalized_slope} \end{equation} 
The deuteron and carbon slopes are recalculated for each model or cutoff variant.

For the isospin dependence, we take the fractional difference between the proton and neutron scale parameters:
\begin{equation}
 I_A=\frac{f_p-f_n}{(f_p+f_n)/2},\qquad \delta_A=\frac{N-Z}{A},
\end{equation}
without deuteron subtraction or cross-section weighting. Note that a tiny nonzero KE asymmetry is observed for isoscalar nuclei, arising from accounting for the slightly different proton and neutron masses. We then fit the asymmetry, $I_A$, vs $\delta_A$ assuming that the asymmetry scales linearly with $\delta_A$. Table~\ref{tab:isospin_fits} gives the slope of the isospin dependence vs $(N-Z)/A$ from the fit to stable and long-lived nuclei, and to all nuclei, excluding A=3 in both cases. Including the unstable nuclei yields a systematically larger isospin dependence.

\begin{table}[htb]
\centering
\caption{Unweighted origin-constrained isospin-fit coefficients, with both $A=3$ nuclei excluded. The stable/long-lived and all-nuclei selections contain 8 and 18 nuclei, respectively. Only three stable/long-lived nuclei have nonzero $(N-Z)/A$ and determine the stable slopes.}
\label{tab:isospin_fits}
\begin{tabular}{rcc}
\hline
Model & ~Stable/long-lived~ & ~All nuclei~\\
\hline
LD & 1.005 & 1.351\\
HV & 1.484 & 1.680\\
KE & 0.667 & 0.929\\
ND & 0.502 & 0.836\\
\hline
\end{tabular}
\end{table}

\bibliography{main}

\end{document}